\documentclass[conference,12pt,onecolumn]{IEEEtran}
\IEEEoverridecommandlockouts
\usepackage{cite}
\usepackage{amsmath,amssymb,amsfonts}
\usepackage{algorithmic}
\usepackage{graphicx}
\usepackage{textcomp}
\usepackage{xcolor}
\usepackage{makecell}
\usepackage{booktabs}
\def\BibTeX{{\rm B\kern-.05em{\sc i\kern-.025em b}\kern-.08em
    T\kern-.1667em\lower.7ex\hbox{E}\kern-.125emX}}

\usepackage{hyperref}

\IEEEpubid{\makebox[\columnwidth]{978-1-7281-2989-1/21/\$31.00~\copyright2026 IEEE \hfill} \hspace{\columnsep}\makebox[\columnwidth]{ }}

\begin{document}

\title{Phase-specific evaluation of Virtual Preparation and Commissioning -- Two industrial cases\\

}

\author{\IEEEauthorblockN{1\textsuperscript{st} Anton Albo}
\IEEEauthorblockA{\textit{Department of Production Engineering Solutions} \\
\textit{Volvo Cars, Manufacturing Digital, Torslanda}\\
Gothenburg, Sweden \\
anton.albo@volvocars.com}
\and

\IEEEauthorblockN{2\textsuperscript{nd} Martin Fabian}
\IEEEauthorblockA{\textit{Department of Electrical Engineering} \\
\textit{Chalmers University of Technology}\\
Gothenburg, Sweden \\
fabian@chalmers.se}

}

\maketitle

\IEEEpubidadjcol

\begin{abstract}

When Virtual Commissioning (VC) is introduced in an implementation project for industrial production systems, the intended verification work needs to be considered together with the preparation of models and the delivery of the resulting digital assets. This broader virtual engineering work is referred to as Virtual Preparation and Commissioning (VPC). This paper examines two industrial projects at Volvo Cars to investigate how differences in these preparations relate to the outcome of VC. One project included virtual work from the earliest prestudy phase, with requirements for verification and model delivery in the procurement documents. In the other, the contractor introduced virtual testing after the available installation window was shortened. Project records and interviews are used to compare the performance of the respective setups, while VC Framework Levels describe the respective technical scope.
Both projects met their shortened installation plans. However, the first project provided more complete verification reports and transferred models for purchaser reuse, whereas the second required further debugging after startup and left the models with the contractor. The comparison therefore considers what was achieved at production start together with the possibilities for continuing and improving the virtual approach after delivery for future projects. From these cases, the paper proposes a phase-specific requirement structure for further evaluation. 

\end{abstract}


\section{Introduction}\label{sec:intro}
The automotive industry continues to intensify its use of digital engineering methods to cope with shorter lead times, increasing product complexity, and growing demands for sustainable and efficient production~\cite{trattner2019product, machado2019industry, stecklein2004error}. To meet these expectations, manufacturers have progressively introduced virtual tools and model-based verification methods to anticipate issues before physical installation and reduce the time spent on-site during system commissioning~\cite{machado2019industry, uhlemann2017digital, Lechler2019, leurent2014fourth, otto2016dual, yildiz2021demonstration, norberger2020holistic, barbieri2021virtual}.

Virtual Commissioning (VC) provides a way to test automation systems before physical installation, using models in place of the equipment that the control system will eventually operate~\cite{richter2016model, konstantinov2022virtual, dahl2017virtual, dahl2016integrated}. For this testing to be useful, the developer needs to know what is to be verified and which parts of the system must be represented. The work therefore starts before the virtual tests themselves. In this paper, Virtual Preparation and Commissioning (VPC) refers to this broader preparation and execution of VC~\cite{dahl2016integrated}, including the arrangements for handing over the models when the project is completed.

However, despite the reported benefits, industrial adoption of VC and VPC remains inconsistent, mainly because it has been hard to show the financial benefits and actual gains compared to traditional development approaches~\cite{frank2019industry, Lechler2019, yildiz2021demonstration, machado2019industry, villagran2019standardization}.

Furthermore, the practical conditions for doing virtual engineering can differ considerably within a large manufacturing company. Some projects have access to suitable models and in-house expertise familiar with the tools, while others need to develop the virtual setup as part of the implementation. These differences make it difficult to judge the expected benefit from the use of virtual methods alone. The financial motivation also remains a concern in the wider adoption of digital technologies, as discussed in~\cite{MARETTO2023576}. 

For the purpose of this paper, three project categories are used to describe different approaches to the implementation process and to what extent virtual work is included:

\begin{enumerate}
\item Traditional implementation projects that follow a conventional workflow, where verification and validation are performed only after installation of the physical equipment, either off-site (supplier's facility) or on-site (end-customer's site).
\item Projects that apply selected virtual test methods, such as process simulation, offline programming, or discrete modeling, but without full integration of the virtual environment into the commissioning workflow.
\item Projects that adopt VC from the onset, where virtual testing and commissioning are embedded throughout the project's life cycle, with structured model management, signal-level integration, and feedback loops connecting virtual and physical verification.
\end{enumerate}

Earlier research carried out by the authors approached the specification problem by classifying the technical domains needed in a virtual production-system representation~\cite{albo2020standardization}. The modular method in~\cite{albo2021modular} then connected these domains through a software setup in which the level of model detail could be adapted to the intended functionality. Together, these approaches provide a way to describe what a virtual setup contains and how its parts are connected. This description spans the signals in the control system, the electrical and mechanical equipment, and their connection to the production-system simulation. The practical implications and extent to which domains are included in an implementation project also raise questions about how the work is agreed with the contractor and what remains available and delivered back to the purchaser after commissioning.

Building on~\cite{albo2020standardization, albo2021modular}, this paper studies two implementation projects at Volvo Cars: robotic stations in the Body Shop (Case~1) and a transportation-system control upgrade in the Paint Shop (Case~2). The first project included virtual activities from the outset. The second was initially planned as a conventional project and added virtual support when the installation schedule changed. Following the work through these two projects makes it possible to examine how their different approaches and preparations relate to delivery, and why the purchaser's opportunities to continue using the models differed after the physical systems had entered production. 

\subsection{Scope and delimitation}

This paper focuses on the implementation phase of production system development within the manufacturing engineering domain at Volvo Cars, for the time period 2020 - 2021, during which the projects were carried out. The purpose is not to evaluate product design or process planning activities but to compare the specification and use of VPC during system implementation. The analysis concentrates on discrete automation systems involving robotics, transportation logistics, programmable logic controller (PLC) logic, and electrical/mechanical equipment, where virtual verification focuses on system and control functionality, as well as process and equipment behavior.

The two projects represent different boundary conditions and degrees of virtual integration within the same company. The comparison concerns their documented implementation work and the outcomes reported by the project teams.

\subsection{Objective and contribution}

The objective of the paper is to investigate how phase-specific specification and the choice of virtual configuration relate to the outcomes of the two projects. Of particular interest is whether meeting the installation target also leaves the purchaser with a digital result that can be used after delivery. To examine this, key performance indicators (KPIs) are used to assess the project outcomes, followed by a discussion of the conditions that may explain the differences. The indicators and their interpretation are described in Section~\ref{sec:methods}. 

The comparison is used to propose a phase-specific requirement structure for future projects. This structure brings the specification of virtual work together with its verification and handover, so that the proposed requirements can be examined in future implementation projects.

\subsection{Outline}

Following the introduction in Section~\ref{sec:intro}, Section~\ref{sec:background} presents the conceptual background and related work. Section~\ref{sec:context} describes the industrial context and development process at Volvo Cars. Section~\ref{sec:methods} presents the research design, data basis, and analytical procedure.
Section~\ref{sec:case} presents the two case studies, while Section~\ref{sec:results} presents the results and cross-case synthesis. Section~\ref{sec:discussion} discusses the implications of the findings. Finally, Section~\ref{sec:future} concludes the paper and outlines future work.

\section{Background and related work}\label{sec:background}

The use of virtual methods in a production-system project depends on what the models are expected to do and how they will be used by the people developing the system. The following section relates these considerations to previous work on VC specification and modular modeling, before introducing the basis for evaluating the two projects.

\subsection{Virtual Preparation and Commissioning in production development}

As described in Section~\ref{sec:intro}, VPC includes the preparation needed to carry out VC. A developer working with a virtual controller needs models that provide the signals and behavior required to execute the intended tests~\cite{dahl2016integrated, dahl2017virtual, albo2020standardization}. Preparing this environment involves deciding which parts of the production system to include and organizing the input data so that the models can be used together to enable tests for verification of functionality~\cite{Hoffmann2010, oppelt2014integrated}. The standardization approach in~\cite{albo2020standardization} addresses the relation between model creation, data structuring, and configuration of behavior models, control logic, and robot programs. By aligning input data from product, process, and resource domains in connection with the real hardware, a coherent digital foundation is sought after for future implementation and commissioning activities~\cite{kritzinger2018digital, albo2021modular}.

Through this integration, VPC establishes a continuous digital thread that connects concept development to plant handover~\cite{negri2017review, Tao2019, jones2020characterising, hyre2021digital, fuller2020digital}. By combining early-phase virtual engineering with control-level validation, engineers can visualize, test, and verify production systems under realistic conditions prior to physical installation~\cite{reinhart2007economic, shahim2016economic, uhlemann2017digital, yildiz2021demonstration, norberger2020holistic, barbieri2021virtual}. The VPC approach aims to minimize late-stage design errors to shorten on-site debugging and ramp-up
times~\cite{stecklein2004error, schamp2018impact, peiris2021re}. In parallel, VPC enhances cross-disciplinary collaboration and strengthens the consistency of information flow between engineering domains~\cite{machado2019industry, article22, villagran2019standardization, de2021design}.

Industrial experience demonstrates that the effectiveness of VPC depends on the quality of its preparation, scope definition, and data consistency~\cite{villagran2019standardization, albo2020standardization}. Even within a single organization, discrepancies emerge when virtual activities are introduced without standardized frameworks that define their role, purpose, and deliverables across project phases~\cite{machado2019industry, article22}.

\subsection{Lack of standardization and variability in practice}

Despite widespread recognition of its potential, VPC adoption across manufacturing industries remains inconsistent. Different plants and contractors interpret the purpose, scope, and required level of detail of virtual activities in diverging ways~\cite{villagran2019standardization, machado2019industry}. Some treat VC merely as a 3D visualization of the process or as an elevated test bed for offline robot programming, while others attempt full co-simulation using virtual PLCs, behavior models, and emulated process dynamics~\cite{albo2021modular}.

The absence of a unified standard defining deliverables, verification procedures, and evaluation metrics has hindered comparison of outcomes and assessment of return on investment~\cite{albo2020standardization, frank2019industry}.

Within larger manufacturing companies, this inconsistency is amplified by variations in plant maturity and contractor practice~\cite{machado2019industry, article22}. Projects may range from traditional development without virtual testing to fully integrated VPC approaches, with little alignment on what to deliver in each phase. The lack of phase-linked specifications results in inconsistent scoping, unclear responsibilities, and variable technical quality~\cite{villagran2019standardization, de2021design}.

Three main issues recur across industrial implementations:

\begin{itemize}
\item Inconsistent project scoping: The virtual extent varies from early feasibility visualization to full functional testing of automation logic.
\item Undefined deliverables: Limited reuse of digital assets and ambiguous ownership of developed models hinder accumulation of experience~\cite{Ouedraogo2025DTDataManagement, Hasan2023NFTDT, Naderi2024DTNFT}.
\item Varied tool integration: Contractors employ different software stacks and interfaces, restricting interoperability and comparability between projects~\cite{albo2021modular, hermann2016design}.
\end{itemize}

This fragmented situation undermines the original goal of VPC to improve predictability through virtual validation. Instead, the outcomes themselves become unpredictable. Moreover, most contractors operate under their own standards and preferred toolchains, which can simplify project execution but complicate data reuse for the organization buying the production system, the purchaser. Intellectual property restrictions may prevent digital assets from being transferred, and the purchaser's limited familiarity with contractor-specific tools can make verification of model quality and test results difficult~\cite{article22, hermann2016design}. These conditions emphasize the need for a framework that ties virtual activities to project phases and defines expected purposes, deliverables, and verification criteria~\cite{albo2020standardization}.

\subsection{Previous research on standardization and modular architectures}

\begin{figure}[ht]
\centering
\includegraphics[width = 0.98\textwidth]{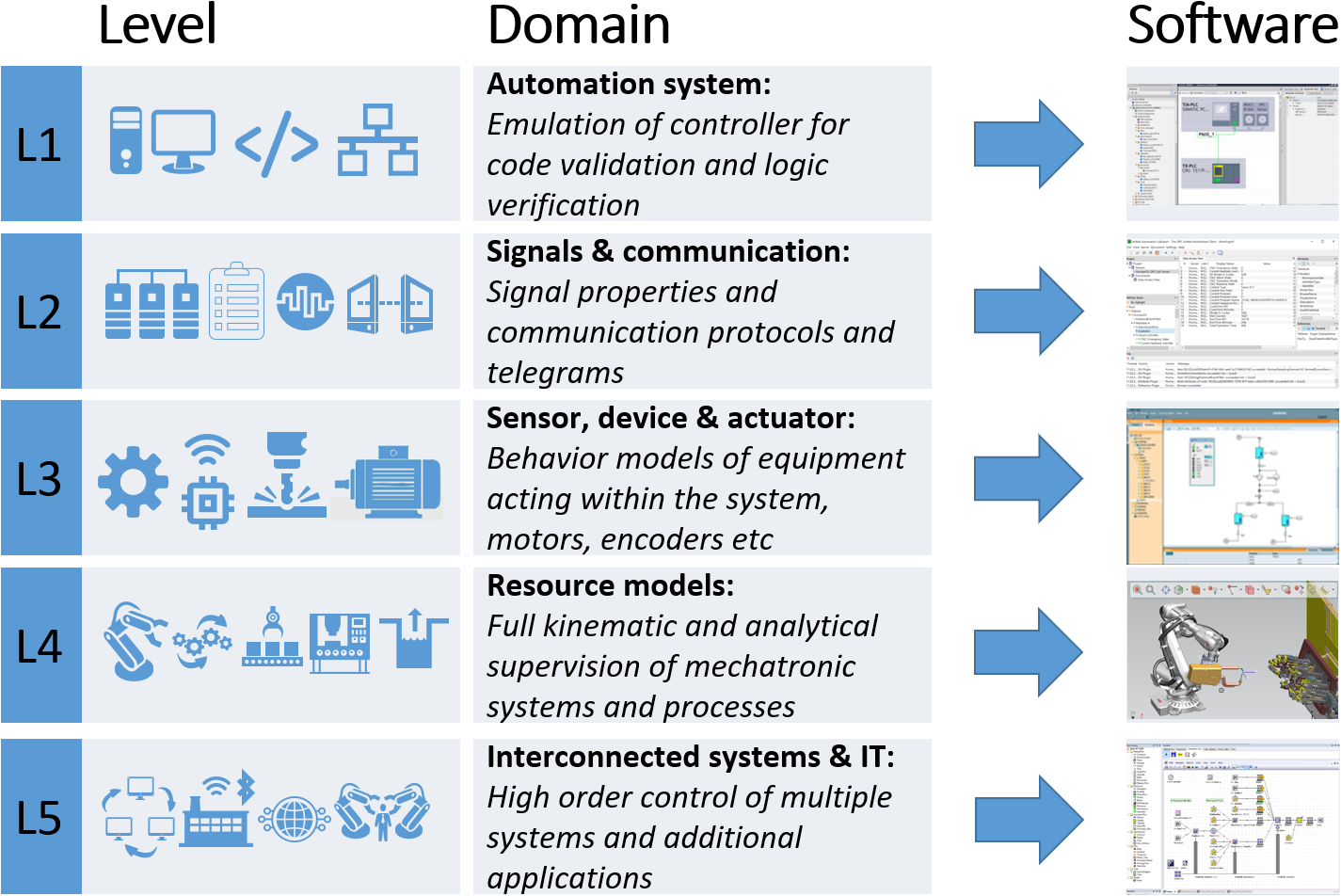}
\caption{Levels of Virtual Commissioning in terms of technical scope and toolchain used, starting from the top domain, Automation system, followed by increasingly expansive interconnected system domains~\cite{albo2020standardization}. A corresponding software is addressed for each domain level, creating the digital architecture/virtual setup elaborated in \cite{albo2021modular}.}
\label{fig:domain}
\end{figure}

Earlier research~\cite{albo2020standardization} introduced VC Framework Levels to describe the technical scope of a virtual production system. The classification starts with the automation system and its signal communication, then includes the behavior of connected devices and the resource models they operate. At the highest level, several systems are connected. Figure~\ref{fig:domain} illustrates this structure and examples of software associated with the different domains.

By dividing a production system into hierarchical layers and corresponding engineering domains, as illustrated in Figure~\ref{fig:domain}, the framework establishes traceability between hardware, control logic, and behavior models, consequently providing a shared vocabulary for specifying virtual activities across disciplines. This classification clarified what each technical domain contributes to a virtual implementation and how its outputs connect through defined interfaces.

Building on this,~\cite{albo2021modular} proposed a modular digital architecture that supports scalable and flexible integration of simulation tools. Instead of relying on a single proprietary software, the architecture combined several domain-specific tools through standardized communication interfaces. This modular setup allowed adaptation of the virtual configuration to different project complexities while preserving structural consistency and interoperability. The conclusion from \cite{albo2021modular} highlighted that tool independence, defined signal exchange, and modular structure are crucial considerations when implementing VPC in large industrial organizations where project prerequisites vary.

A key insight from \cite{albo2020standardization} and~\cite{ albo2021modular} is that the level of model fidelity must be sufficient for reliable verification without exceeding practical computational limits. As each technical domain can differ in modeling resolution, a balanced approach is required to maintain test relevance while ensuring simulation efficiency~\cite{Song2019}. Together, the frameworks define what to structure and how to integrate it.

\subsection{Evaluation of Virtual Commissioning and virtual scope}

Industrial projects applying VC, if measured, are typically evaluated through conventional performance indicators such as reduction of on-site commissioning time, improved start-up reliability, and lower project cost~\cite{schamp2018impact, frank2019industry}. Recent reviews seen in~\cite{STRIFFLER2023664, MARETTO2023576} also note that VC remains methodologically uneven with respect to evaluation design and case comparison, despite its lifecycle relevance and sensitivity to model depth and scope choices. The indicators reviewed in~\cite{MARETTO2023576} serve as practical measures of efficiency and return on investment, but provide limited insight into why performance differs between projects. Particularly, they do not by themselves explain how the technical scope of the virtual setup relates to the observed results.

In earlier research~\cite{albo2020standardization}, VC Framework Levels were introduced to classify the structural scope and domain composition of virtual representations of production systems in the two use cases. Their performance is assessed separately through the KPI framework in Section~\ref{sec:methods}. This allows the comparison to, for instance, take into account the fact that a robot-station project and a transportation-system upgrade have different verification needs, rather than treating the extent of their virtual models as a measure of success.

\subsection{Rationale for the present study}

The two implementation projects at Volvo Cars provide an opportunity to follow these questions through work carried out by external contractors. Case~1 included VPC from the earliest phases, whereas Case~2 introduced virtual testing after a change in the installation schedule. Their different starting conditions are reflected in the specifications and in the models available to the purchaser at handover. By examining how this developed during each project, the study uses VC Framework Levels~\cite{albo2020standardization} as a basis for describing the setups and derives a provisional requirement structure for further project evaluation.

\section{Industrial Context and Development Process}\label{sec:context}

Both projects were carried out within Volvo Cars' manufacturing engineering organization and followed the company's implementation process between 2020 and 2021. To follow the development of their virtual work, the process and its use in contractor delivery are described below, together with the software configurations used in the two cases.

\subsection{Volvo Cars implementation process}

\begin{figure}[ht]
\centering
\includegraphics[width = 0.98\textwidth]{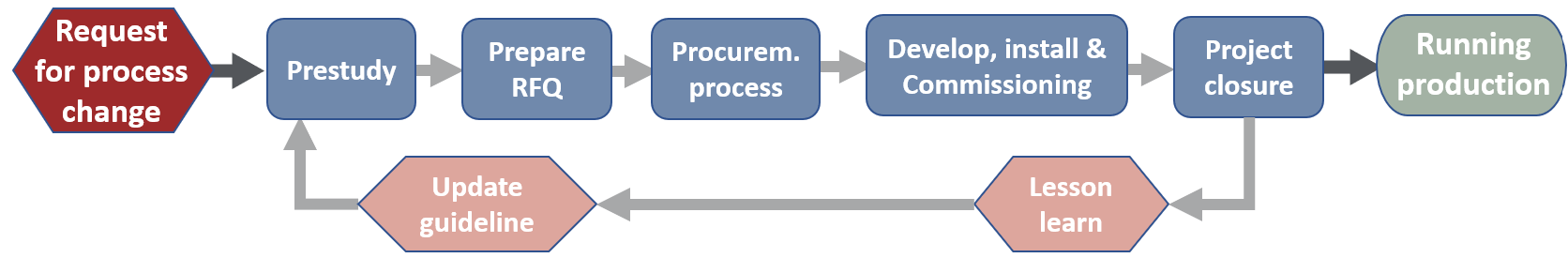}
\caption{Illustration of the development process at Volvo Cars, starting from a request for change followed by the five consecutive phases of development before the final delivery of a new production system, together with a feedback loop with lessons learned (project evaluation) and updated work guidelines for the next project.}
\label{fig:tp}
\end{figure}

At Volvo Cars, the industrial context of this study follows a phase-gated development process comprising Prestudy, Request For Quotation (RFQ), Procurement, Construction and Installation, Commissioning, and Project Closure (handover to production), executed either through external contractor delivery or internal implementation. Figure~\ref{fig:tp} gives an overview of the process, starting with a request for change followed by the five consecutive development phases for an implementation project team at Volvo Cars, which are revisited throughout this paper.

\subsection{Contractor-delivery and RFQ logic}

In externally executed projects, the purchasing customer (Volvo Cars) formalizes its intent in an RFQ compendium specifying scope, standards, verification protocols, and required digital deliverables. This governs contractor execution and acceptance milestones such as design reviews and Factory Acceptance Tests (FAT). Internally executed projects follow the same phase logic but with fewer contractual constraints on data and interface definition.

For projects employing virtual methods, this process structure has important considerations to be made. In contractor-run projects, the purchasing customer must invest substantial effort early in the process to specify VPC-related requirements, including different types of model requirements, software environments, interoperability standards, and the format of virtual assets upon project closure and project handover~\cite{leurent2014fourth, otto2016dual, albo2020standardization, hermann2016design, chu2019strategic}. Without such preparation, the ability to trace, verify, and reuse virtual work is limited~\cite{albo2020standardization}.

\subsection{Role of VPC in the phase-gated process}

The project categories in Section~\ref{sec:intro} differ in when virtual work is introduced and how it is included in the delivery. VPC, as defined there, connects the preparation for VC with the arrangements for its digital results. Following the project phases therefore makes it possible to see when requirements were established, how the virtual work was used during development, and what the purchaser received at closure.

\subsection{Case boundary conditions and virtual configurations}

Both cases are conducted within Volvo Cars' manufacturing engineering organization and follow the company's standard contractor-delivery procedure for implementation projects. The two cases constitute the only documented projects, at the time of the study, with accessible technical and procedural material that combines (i) a contractor-executed project structure with RFQ and acceptance milestones, and (ii) a software-in-the-loop (SIL) setup where PLC logic executes against simulated behavior models.

\begin{figure}[ht]
\centering
\includegraphics[width = 0.98\textwidth]{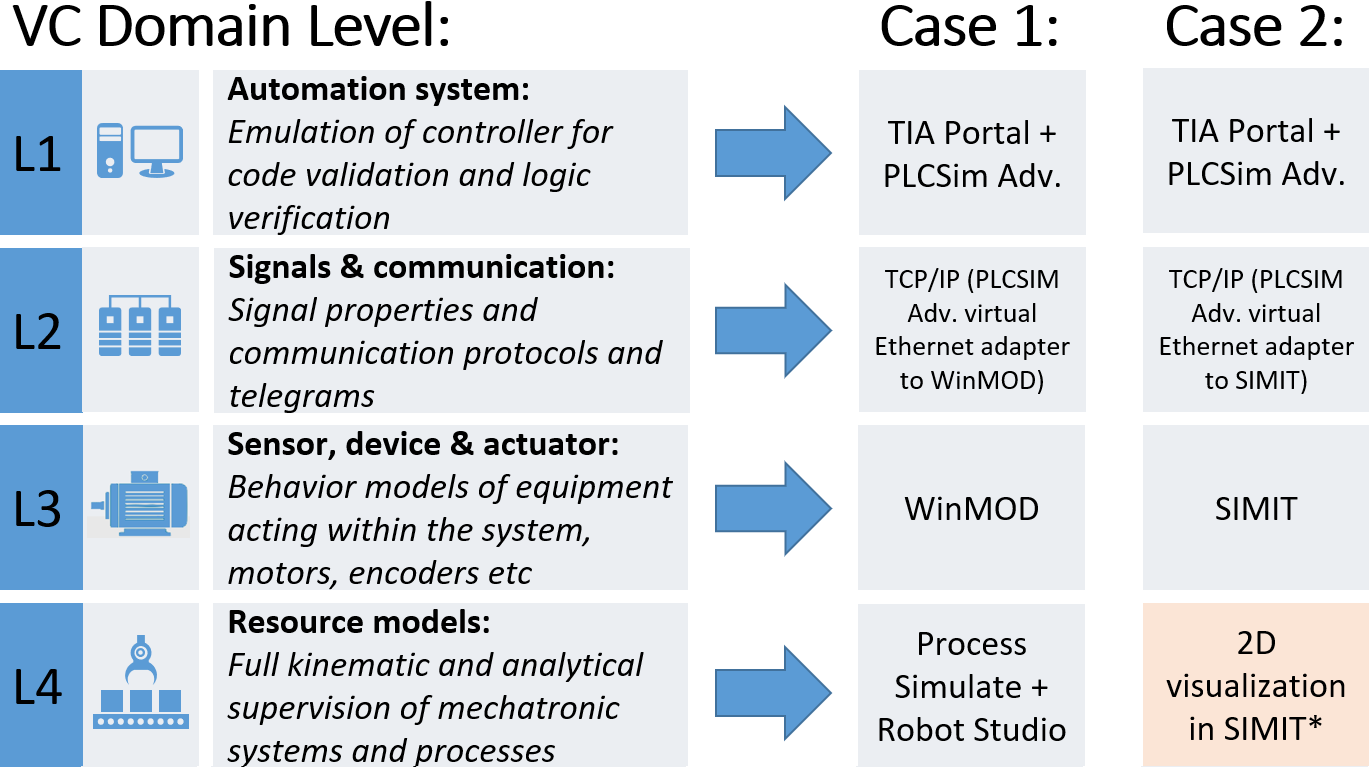}
\caption{Software-in-the-loop virtual commissioning configurations for the two industrial cases, structured by VC domain level (L1--L4). Both cases use TIA Portal and PLCSIM Advanced for controller emulation (L1) and TCP/IP communication via the PLCSIM Advanced virtual Ethernet adapter (L2). Case~1 connects the virtual controller to WinMOD for device and actuator behavior modeling (L3) and to resource-domain simulation in Process Simulate and RobotStudio (L4). Case~2 connects the virtual controller to SIMIT for behavior modeling (L3) and uses 2D visualization within SIMIT for the resource-domain representation (L4).}
\label{fig:setup}
\end{figure}

Both projects apply SIL, but they use different software suites and different degrees of resource-domain representation. Figure~\ref{fig:setup} provides an overview of the two virtual configurations and their tool coupling.

Case~1 uses a SIL configuration where PLC software is developed in TIA Portal~\cite{siemens_tia_portal} and executed through a virtual PLC environment based on PLCSIM Advanced~\cite{siemens_plcsim_advanced}. Device and process behavior are represented in WinMOD~\cite{winmod_platform}, and resource-domain visualization and robot station verification are performed in Process Simulate~\cite{siemens_process_simulate} and RobotStudio~\cite{abb_robotstudio}. The configuration supports integrated verification of control logic, signal interfaces, behavior models, and resource interactions.

Case~2 uses a SIL configuration where PLC software is developed in TIA Portal~\cite{siemens_tia_portal} and executed against behavior-level simulation in SIMIT~\cite{siemens_simit}. The configuration focuses on functional verification of PLC logic, I/O mapping, and safety-related sequences, with a lesser extent of 3D resource-domain simulation compared to Case~1.

The common procurement process provides a starting point for comparing the projects, while their different technical tasks explain why the virtual configurations were not the same. The analysis therefore follows each setup in relation to the work it was intended to support.

\section{Methods}\label{sec:methods}

The study follows the two implementation projects from their initial specifications to installation and handover. This section describes what data are collected from the project records and interviews, and how they are used to reconstruct the work before, in Section~\ref{sec:results}, comparing the results.

\subsection{Research design}

Each case is an implementation project at Volvo Cars, following the development phases from prestudy to project closure in Figure~\ref{fig:tp}. Handover is included in closure, as described in Section~\ref{sec:context}. The purpose is to investigate how VPC was specified and carried out in these projects, and to examine possible explanations for the differences in their outcomes.

Since consistent quantitative data are limited by differences in contractor documentation and data formats, the analysis relies mainly on reconstructing the work through the project phases. Quantitative measures are used where they are available. Organizing the material in this way allows the specifications to be followed through development and delivery, although the detail that can be established depends on the records available for each project.

\subsection{Case selection and boundaries}

The selected cases were the only documented contractor-executed implementation projects within the standard RFQ-based delivery process that combined formal acceptance milestones with software-in-the-loop execution against behavior models. Earlier internal projects were excluded since they either functioned primarily as pilot demonstrations, relied on offline programming or visualization alone, used non-standard software environments, or implemented simplified or invasive logic workarounds rather than representative behavior-model execution.

\subsection{Data collection}

Empirical material is collected from the operational records of the two projects. Primary sources include RFQ documentation, design-review protocols, FAT records, commissioning logs, issue trackers, lesson-learned material, project time plans, handover checklists and protocols, and final handover deliverables. Where accessible, PLC programs and simulation files from WinMOD~\cite{winmod_platform}, SIMIT~\cite{siemens_simit}, and Process Simulate~\cite{siemens_process_simulate} are reviewed to map how the virtual verification was technically executed.

To complement document analysis, six non-structured interviews were used as supplementary evidence, three per case, conducted before and after installation. Respondents included PLC engineers, robot engineers, project leads, and team managers. For Case~1, interviews were conducted on 14 June, 18 October, 23 December, 2021. For Case~2, interviews were conducted on 20 April, 30 September, and 14 October, 2021.

The interviews and project records were summarized in internal notes. They were mainly used to clarify the project intent and the teams' experience where the formal records did not fully explain a decision or a reported problem. The interviews were not treated as a fully coded qualitative corpus; instead, they were used to clarify and corroborate case reconstruction derived from the document base.

Document records formed the primary evidentiary base, while interviews were used to clarify intent, perceptions, and gaps where the documentary material was incomplete or did not capture the internal project perspective.

\subsection{Data organization and analytical scope}
The collected data are organized by project phase, see Figure~\ref{fig:tp}: Prestudy, Preparation of RFQ, Procurement, Development \& Commissioning (including VC), and Project Closure (Handover). For each phase, the reconstruction records what was specified, what virtual work was carried out, and what effects or deviations were reported as the project progressed. The same questions are applied to both cases so that differences in their specifications can be followed through to execution and asset delivery.

\subsection{Case evaluation and explanatory conditions}

The two projects cannot be compared adequately through completion alone. A system may be installed within the available time window while still requiring substantial work after production starts. Similarly, the physical installation may function even though the purchaser cannot continue working with the virtual models on which it was based. The comparison therefore considers several aspects of project performance. This follows the general argument for combining complementary performance measures rather than relying on a single outcome~\cite{kaplan1996using}. \cite{DELRIOORTEGA2013470} further emphasize that indicators need explicit definitions and a traceable relation to the process and data from which they are assessed.

The assessment dimensions used here were developed for the present study to reflect the outcomes that could be examined consistently in the two cases. The dimensions are:

\begin{enumerate}
\item \textbf{Delivery outcome}, capturing the extent to which the project achieved its required startup or installation objective within the actual time constraints of the case.
\item \textbf{Verification effectiveness}, capturing the extent to which virtual work detected, clarified, or prevented issues before physical installation and reduced uncertainty during commissioning.
\item \textbf{Readiness quality}, divided into \textbf{startup readiness} and \textbf{handover maturity}, distinguishing readiness at the point production had to start from the maturity of the delivered solution at a stable and quality-assured handover.
\item \textbf{Continuity and reuse potential}, capturing whether the achieved digital result could be continued, reused, maintained, or adapted after installation.
\item \textbf{Scalability and dependency profile}, capturing the extent to which the achieved result depended on exceptional individuals, exceptional effort, or fragile local conditions rather than on a repeatable working model.
\end{enumerate}

The last two dimensions extend beyond directly observed delivery. They are therefore assessed as case-based potential rather than demonstrated long-term reuse or scalability. Each dimension was rated on a five-point ordinal scale, where 1 indicates very weak, 2 weak, 3 adequate, 4 strong, and 5 very strong. Readiness quality receives separate ratings for startup readiness and handover maturity, resulting in six ratings across the five dimensions. The author assigned the ratings from project records and interview clarification. They are used to structure comparison within these two cases and are not presented as validated KPIs or as a generally applicable measurement instrument.

The performance assessment describes how the projects differed. A second part of the analysis considers project conditions that may help explain those differences. This separation is consistent with the concern in realist research for explaining outcomes in relation to context~\cite{wong2018realist}. The present study does not, however, conduct a realist review or test context--mechanism--outcome configurations. 

In this study, the following six explanatory conditions organize the cross-case interpretation:

\begin{enumerate}
    \item timing of virtual integration;
    \item scope--purpose fit, referring to how well the represented domains and level of detail matched the intended verification task;
    \item contractual and governance anchoring;
    \item verification-chain coherence;
    \item competence and organizational absorption; and
    \item ownership and asset accessibility.
\end{enumerate}

These conditions were defined for the present comparison and should be read as empirically informed explanations to be examined against the evidence in each case, rather than as independently established causal mechanisms. Some observations contribute to both parts of the analysis. Model transfer, for example, bears on the assessment of continuity and reuse as well as the interpretation of ownership and asset accessibility.

\subsection{Quantitative provenance and scoring basis}

The quantitative measures were traced by the authors to the project time plans and delivery records, supported by handover checklists and lesson-learned material. Some values were directly logged, whereas others were reconstructed or complemented by the project teams before being checked against the available records. The numbers are therefore used as operational measures within these cases, with interview clarification where necessary.

For Case~1, the time comparison refers to an earlier project of similar scope. The new installation was planned with a period two weeks shorter, based on the expected efficiency of VC, and the project met this plan. Case~2 has a different baseline: its own installation window was reduced from four weeks to three following a plant-owner directive. Completing the work within that revised window shows that the delivery target was met, but does not establish what would have happened without VC. The two baselines are kept separate in the analysis, since neither provides an isolated measure of the time saved by virtual work.

\subsection{Virtual scope and domain sufficiency}

The virtual configurations are described using VC Framework Levels~\cite{albo2020standardization}. Case~1 included control emulation, behavior modeling and resource-domain simulation for the robot stations. Case~2 concentrated on the behavior needed for control and signal verification in the transportation systems, with 2D visualization in SIMIT. The extent of each setup is considered in relation to its intended verification task. This avoids treating the broader robot-station model as inherently more complete for the purpose of the transportation upgrade. No separate scope score is assigned.

\subsection{Analytical procedure}

Each case is first reconstructed independently, following the sequence of virtual and physical activities and the records associated with them. Milestones and commissioning duration are considered together with checklist outcomes and handover status. Where the records are incomplete, the interpretation draws on agreement between available documents and clarification from the interviews.

The comparison then brings the two reconstructions together in the KPI profile (Table~\ref{tab:kpi}) and the explanatory-condition matrix (Table~\ref{tab:mech}). Differences in the results are considered alongside the timing and specification of the virtual work. From this comparison, a provisional phase-specific requirement structure is developed in Table~\ref{tab:req} for examination in future projects.

\subsection{Reliability and validity}

A consistent protocol is applied across both cases to guide document extraction, interview summarization, and data interpretation. Each analytical claim is linked to one or more verified artifacts or convergent interview statements. Triangulation between data types mitigates bias from incomplete documentation.

The study is constrained by practical conditions typical of industrial research: heterogeneous contractor tools, restricted access to proprietary model data, and variable detail in log records. These conditions limit both the quantitative comparison and the precision of the scoring anchors. The resulting explanations should therefore be understood in relation to the two projects from which they were developed.

\section{Case Studies}\label{sec:case}

The two projects were carried out by external contractors during 2020 and 2021. Their development is described below using the phase structure of Figure~\ref{fig:tp}, with Installation and Project Closure discussed separately where remaining work continued after production startup. The account follows the project records and interview material described in Section~\ref{sec:methods}.

\subsection{Case 1 -- Robotic stations at the Body Shop}

The project concerned the design and implementation of sixteen new robot stations for spot-welding and marriage of under-body components. It was initiated as a VC-integrated project from the prestudy phase, with explicit RFQ requirements for virtual verification and delivery of digital assets. The responsible industrialization team possessed high competence in PLC and robotics, although limited prior experience of executing VC in full scale. Experience gained from a previous traditional project was therefore used to guide the new specification work.

The wider project comprised twenty-five stations in total, controlled by twelve PLCs and forty-two robots performing spot welding, nut running, and gluing operations.
The applied virtual configuration corresponds to VC Framework Level 4, representing a fully integrated setup between the control, behavior, and resource domains using 3D simulation.

\subsection*{Phase-Linked Evidence Reconstruction}

\textbf{Prestudy phase:}
Domain-specific checklists were prepared to determine which FAT-related functions could be virtually verified. Requirements for virtual deliverables were added to the RFQ together with CAD models of critical tooling. Target outcomes defined by the purchaser focused on reducing commissioning time and improving consistency of verification.

\textbf{RFQ and Procurement phase:}
The RFQ specified the software environment (TIA Portal, WinMOD, Process Simulate, and RobotStudio) and required virtual FAT sessions with traceable verification protocols. Complete design reviews had to be purchaser-approved before VC could start, and the contractor was required to use purchaser-provided start packages, templates, libraries, and verification checklists. The same contractor resources were expected to remain responsible across design review, VC, and on-site commissioning, and all VC-related files were required to be delivered in native format for purchaser reuse and further development.

\textbf{Development and Virtual Commissioning phase:}
The contractor implemented an integrated setup consisting of TIA Portal for control development and emulation, WinMOD for device-level behavior models, Process Simulate for kinematic validation and collision analysis, and RobotStudio to emulate robot controllers and SafeMove-related functionality beyond what Process Simulate alone could represent. Real-time communication between the PLCs and 3D models enabled co-simulation of complete sequences and safety interlocks.

Due to geographical distance, all verification sessions were carried out online. Each PLC underwent a two-week virtual verification cycle, and the recorded simulation sequences were later used as reference during physical FAT execution. Repeatability across multiple similar stations improved the efficiency of later VC sessions over time.

\textbf{Installation and Project Closure phase:}
All virtual sessions were finalized before the summer 2021 shutdown, in line with the project requirement that VC should be completed at least two weeks before on-site commissioning. The recorded verification sessions were used as ideal-state documentation to support on-site commissioning and final acceptance. The project also included substantial front-loaded development of reusable behavior models for standard electrical and mechanical components, and ownership of these models was contractually secured to support future purchaser reuse. Not all safety verification could, however, be closed virtually, since final confirmation still requires physical hardware.

\subsubsection{Observed Effects and Evaluation}

\begin{itemize}
\item \textbf{Time:} Compared to the prior comparable implementation used as planning baseline, the on-site installation period was reduced from six to four weeks. In the present study this is treated as evidence of a shorter commissioning phase under a preplanned VC-integrated setup, rather than as a standardized efficiency benchmark.
\item \textbf{Cost:} The project account reports reduced rework and travel alongside the additional virtual preparation effort.
\item \textbf{Software readiness:} High - all PLC programs and robot sequences were verified prior to installation.
\item \textbf{Digital asset reuse:} Enabled - verified models were transferred and stored for internal adaptation.
\end{itemize}

In descriptive terms, Case~1 used a broader virtual setup corresponding to VC Framework Level~4, with integrated control, behavior, and resource-domain representation suitable for extensive pre-install verification and later reuse. The setup therefore reflects broad virtual scope with strong domain sufficiency for the intended project purpose, while still leaving some final safety confirmation dependent on physical hardware.

\subsection{Case 2 -- Control-system upgrade of transportation system}

This project involved a large brownfield modernization of several transportation systems within the paint shop, including replacement of four control systems and upgrade of a fifth, new cabinets and rewiring, field installations, motor and drive replacement, safety-function updates, HMI replacement, software redevelopment, and updated documentation within a Siemens/TIA/Profinet-oriented architecture. No virtual activities were initially planned; however, when the available installation window was shortened from four to three weeks, the contractor proposed to perform VC without additional cost as a schedule-risk mitigation measure. The purchaser provided existing PLC programs and wiring schematics, but no digital models. The resulting configuration represents VC Framework Level 3, focusing on functional verification of control logic and I/O signals without resource-level modeling.

\subsection*{Phase-Linked Evidence Reconstruction}

\textbf{Prestudy phase:}
Virtual testing was not included in the initial scope. After the time-plan change, management approved the contractor's proposal to implement virtual verification to mitigate schedule risk.

\textbf{RFQ and Procurement phase:}
The original RFQ contained no clauses specifying VPC deliverables, which resulted in an undefined scope for virtual activities and the absence of a standardized verification template.

\textbf{Development and Virtual Commissioning phase:}
The contractor used the TIA Portal for PLC development and SIMIT for behavior-level simulation of transportation functions and safety circuits. The setup represented a 2D abstraction adequate for verifying logic consistency and signal integrity. No 3D resource simulation was required for the intended project purpose, since the primary need was control and signal verification for conveyor and transportation functions. Progress tracking was attempted using an agile-inspired “burndown chart” introduced by the purchaser team, but it was not formally integrated into the project agreement and was therefore applied inconsistently.

\textbf{Installation and Handover phase:}
The system was delivered on schedule and met the immediate requirements for production start. However, the virtual models were not transferred to the purchaser because a delivery handover was not included in the original agreement, and later discussion of model transfer was rejected on intellectual-property grounds. Interviews and lesson-learned material indicate that the approach improved readiness for installation but lacked transparency in verification reporting, and that further debugging and improvement continued during planned weekend stops after startup.

\subsubsection{Observed Effects and Evaluation}

Installation was completed within the revised three-week window and the system was ready for production startup. Key sequences had been virtually verified, but further debugging was needed after restart before the remaining work could be closed. The narrower setup was suited to the immediate control and signal-verification task; the project did not require the 3D resource simulation used for the robot stations in Case~1.

The additional virtual effort was absorbed by the contractor, so it did not result in an extra charge to the purchaser. This describes the commercial arrangement rather than the total cost of VC across both organizations. The purchaser also had no access to the virtual models after delivery. They remained with the contractor, whose subsequent use of them was not assessed.

\section{Results and Cross-Case Synthesis}\label{sec:results}

The two projects achieved their immediate installation targets, but differed in the verification work completed before installation and in what was handed over to the purchaser. This section compares those outcomes using the project records and the assessments described in Section~\ref{sec:methods}.

\subsection{Quantitative outcomes and traceable case indicators}

In Case~1, sixteen new robotic stations were developed as part of the Body Shop project, with virtual verification included from the outset. The on-site installation took four weeks, compared with six weeks for the earlier implementation used as a planning baseline. Handover material indicates that substantial software verification had been completed before site work and that models were transferred for later purchaser use.

Case~2 completed the replacement of four transportation control systems and the upgrade of a fifth within its revised three-week window. Here, the comparison is with the project's own earlier four-week plan. Records and lesson-learned material describe virtual work as supporting startup readiness, although debugging continued after restart. The models were retained by the contractor.

The measures were reconstructed from project records and team reporting as described in Section~\ref{sec:methods}. Because the baselines differ, the installation periods are used to describe the outcome of each project rather than calculate a common efficiency percentage. The virtual setups also served different tasks: resource-domain simulation was part of the robot-station verification, while the transportation upgrade concentrated on control and signal behavior.

\subsection{Comparative KPI profile}

Table~\ref{tab:kpi} presents the author-assigned scores for the two cases. The profile follows the five dimensions in Section~\ref{sec:methods}, with startup readiness and handover maturity scored separately. Delivery and verification scores draw on the reported project outcomes; continuity and scalability also involve judgments about the possibilities for using the digital result beyond the immediate project. The accompanying notes explain the basis of the comparison under each project's conditions.

\begin{table*}[ht]
\caption{Comparative KPI profile for the two cases}\label{tab:kpi}
\begin{tabular}{p{3.8cm}ccp{10.5cm}}
\toprule
\textbf{KPI dimension} & \textbf{Case 1} & \textbf{Case 2} & \textbf{Comparative note} \\
\midrule
Delivery outcome & 5 & 4 & Case~1 met a deliberately shortened installation plan relative to the prior comparable baseline; Case~2 met a severely compressed shutdown window and achieved production start on time. \\
Verification effectiveness & 5 & 3 & Case~1 used traceable virtual FAT sessions, recorded sequences, and linked verification protocols; Case~2 achieved useful pre-install control verification but with weaker reporting transparency and narrower scope. \\
Startup readiness & 5 & 4 & Case~1 entered installation with verified PLC programs and robot sequences; Case~2 reached startup in time with key sequences verified, but under tighter residual uncertainty. \\
Handover maturity & 4 & 2 & Case~1 completed structured handover with transferred files and recorded verification material, although some safety confirmation still required hardware; Case~2 required continued debugging after restart and lacked mature closure reporting. \\
Continuity and reuse potential & 4 & 1 & Case~1 secured transfer of native files and reusable behavior models, though ongoing usability still depends on purchaser competence and software stewardship; Case~2 did not transfer the virtual models to the purchaser. \\
Scalability and dependency profile & 3 & 2 & Case~1 appears more reproducible but still depends on competence to maintain WinMOD-based assets; Case~2 relied more heavily on contractor initiative, late problem-solving, and key-person capability under pressure. \\
\bottomrule
\end{tabular}
\end{table*}

Case~2 scores strongly on delivery outcome and startup readiness, reflecting completion within the revised installation window. The difference becomes more apparent at handover during Project Closure, where further debugging was needed and the purchaser did not receive the models. Case~1 has a more even profile because its delivery was accompanied by more complete verification records and asset transfer, although continued use of those assets still depends on purchaser competence and software maintenance.

\subsection{Explanatory conditions associated with KPI divergence}

To examine how these differences developed, Table~\ref{tab:mech} places the project conditions alongside each other. In Case~1, the virtual work was included in the procurement requirements and followed through the verification sessions. In Case~2, it was added after the schedule changed, without the same original agreement on reporting or model delivery. These circumstances provide possible explanations for the profiles, using the same underlying case material as the KPI assessments.

\begin{table*}[ht]
\caption{Explanatory conditions associated with differences between KPI profiles}\label{tab:mech}
\begin{tabular}{p{3.9cm}p{6.4cm}p{6.4cm}}
\toprule
\textbf{Explanatory conditions} & \textbf{Case 1} & \textbf{Case 2} \\
\midrule
Timing of virtual integration & Introduced from prestudy and linked to RFQ, review, VC, and commissioning sequence. & Introduced reactively after schedule compression as a mitigation measure. \\
Scope-purpose fit & Broad setup matched the need for multidomain robot-station verification and later reuse. & Narrower setup matched the immediate control and signal-verification need of the transportation upgrade. \\
Contractual and governance anchoring & Toolchain, verification sessions, native-file delivery, and handover were contractually defined. & Virtual work had no original contractual basis, and later work procedures remained weakly anchored. \\
Verification-chain coherence & Virtual sessions, FAT logic, checklists, and on-site commissioning formed one traceable chain. & Verification helped startup preparation, but the chain from simulation to formal acceptance and closure remained less transparent. \\
Competence and organizational absorption & Stronger local technical backing supported follow-up and later reuse, but continued benefit still depends on software stewardship. & Limited purchaser-side VC competence reduced the ability to absorb, evaluate, and continue the digital result after delivery. \\
Ownership and asset accessibility & Verified models and files were transferred for purchaser-side adaptation and future reuse. & Models remained with the contractor and were later withheld on intellectual-property grounds. \\
\bottomrule
\end{tabular}
\end{table*}

\subsection{Cross-case synthesis}

The cross-case synthesis shows that the observed differences cannot be reduced to a simple distinction between more virtual work and less virtual work. Case~1 combined early integration, stronger governance anchoring, a coherent verification chain, and asset transfer. Case~2 showed that even late, bounded virtual work can provide operational value when it fits the immediate project purpose. The major divergence lies instead in whether that value remained localized to one pressured delivery situation or could be stabilized into a more durable organizational capability.

This separation between observed KPI performance and explanatory conditions is important for interpretive fairness. Case~2 should not be read as unsuccessful merely because it had weaker continuity and governance anchoring. Rather, it demonstrates that the VC concept can support delivery under difficult conditions, while also showing that such success does not by itself establish a stable or reusable organizational model. The phase-specific baseline proposal derived from these patterns is therefore discussed in Section~\ref{sec:discussion} as a provisional framework rather than as a validated standard.

\section{Discussion}\label{sec:discussion}

For the purchaser, completing an installation and receiving a useful digital result are related, but they are not the same outcome. Both projects reached production startup within the time available. The virtual work leading up to that point had been arranged differently, and this became apparent when the remaining verification and model handover were considered. The discussion therefore follows what those arrangements meant for each project and how the experience could inform later specifications. 

\subsection{Interpreting the KPI profile through the project conditions}

Case~2 is of particular interest because VC was introduced after the installation window had already been compressed. The setup was directed towards the control and signal behavior needed for the transportation upgrade, and the system entered production on time. This accounts for the stronger delivery and startup scores. It also shows why a narrower virtual scope should not be treated as a poor result in itself: the intended task did not call for the resource simulation detail level used in the robot-station project.

The difficulties appeared in closing the remaining work and continuing the digital result. Virtual activities had not been specified in the original RFQ, reporting was less transparent, and the purchaser could not obtain the models when transfer was discussed later. These conditions provide a possible explanation for the weaker handover and continuity assessments. The models were still held by the contractor, so the lack of purchaser access does not establish that the virtual work had no further use elsewhere.

In Case~1, the requirements were established before development and included native-file delivery. The verification sessions and their records could be followed through to physical commissioning, and the models were handed over for purchaser adaptation. This provided better conditions for continuing the work internally. Maintaining that opportunity would still require people who can work with the software and keep the models usable as the production system changes. Ensuring that the developed digital models are delivered according to agreement enables a starting point for reuse, which, according to \cite{albo2020standardization}, is a prerequisite that would improve a future planned project.

\subsection{Performance assessments and explanatory conditions}

The distinction between immediate delivery and continued model use is the reason for retaining several KPI dimensions. A single outcome score would conceal the fact that Case~2 delivered within its plan while leaving substantial limitations at handover. At the same time, the profile depends on how the evidence is interpreted. The absence of model transfer informs both the continuity score and the explanation concerning ownership; those are two uses of the same evidence. The present analysis makes this relationship explicit rather than treating the explanatory matrix as independent confirmation of the scores.

Scalability requires particular care because neither project was followed through a series of subsequent implementations. The assessment concerns the dependencies visible in the working arrangements, including the competence needed to maintain the models. Similarly, the cases show different choices of virtual scope but do not test what would have happened with excessive or insufficient model detail.

\subsection{Relation to earlier literature}

In the present study, the specification approach in~\cite{albo2020standardization} and the modular setup in~\cite{albo2021modular} are examined in two contractor-executed industrial projects. Such project deliveries are still uncommon in the VC literature, and direct comparison between them is even less developed. In~\cite{MARETTO2023576}, relatively few real-life VC cases are scientifically documented, including the limited use of performance evaluation across industrial digitalization studies at the time the present study was conducted. The two cases add comparable outcomes from project execution, while the observed difficulties with model integration, transfer, and continued use align with the lifecycle concerns identified by~\cite{STRIFFLER2023664}.

The comparison also responds to the lack of a consistent basis for evaluating VPC implementations. Using several dimensions makes it possible to retain differences between delivery, verification, readiness, and continued use instead of reducing the project to one outcome, following the broader purpose of multidimensional performance assessment~\cite{kaplan1996using}. The explicit definition of the explanatory conditions and connection to case evidence reflect the concern for traceable indicators described in~\cite{DELRIOORTEGA2013470}, although that work does not provide measures for this type of project. 

Examining the resulting scores together with the conditions found in each project also follows the realist concern with outcomes and their context~\cite{wong2018realist}, without treating these conditions as independently established causes. The presented method gives the project records and interview accounts a common structure, which helps to identify where the material supports a similar assessment and where interpretation remains uncertain. With only two cases, this provides a basis for discussing agreement and disagreement around project performance.

\subsection{Derived baseline and implications}

The experience from the two projects suggests that decisions about virtual work need to be followed beyond the initial choice of software. In Case~1, the procurement requirements included both verification and the later delivery of files. In Case~2, the discussion about model access took place after virtual work had been introduced and did not result in transfer. Table~\ref{tab:req} uses this contrast to propose requirements that can be considered at each stage of a future project, from the initial scope to project closure.

\begin{table}[ht]
\caption{Phase-specific baseline for VPC requirements}\label{tab:req}
\centering
\begin{tabular}{|p{2.2cm}|p{4.2cm}|p{4.2cm}|p{4.2cm}|}
\hline
\textbf{Project Phase} & \textbf{Specification Focus} & \textbf{Verification and KPI Link} & \textbf{Deliverable / Responsibility} \\ \hline
Prestudy & Define target system scope, reference architecture, expected virtual scope and domain emphasis, with reference to VC Framework Levels where relevant. & Identify measurable objectives: lead-time target, expected rework reduction, and reusability goal. & Internal engineering lead prepares baseline model structure and defines domain ownership. \\ \hline
RFQ Preparation & Translate prestudy targets into explicit contractual clauses: software environment, domain-sufficiency expectations, test protocols, and asset-delivery formats. & KPI linkage to planned vs. actual commissioning time and documented readiness targets. & RFQ appendix defines VC scope, deliverables, and verification methods. \\ \hline
Procurement & Require contractor demonstration of tool interoperability and capability for co-simulation. & Verification of interface compatibility and data-exchange robustness. & Proof-of-concept validation; interoperability test results archived. \\ \hline
Development and VC & Execute co-simulation according to defined domain responsibilities and maintain traceability between VC results and FAT checklists. & KPI linkage to verification effectiveness, startup readiness, and documented deviations between virtual and physical verification. & Simulation and test protocols submitted after each VC cycle; consolidated verification report. \\ \hline
Installation and Handover & Integrate VC results with on-site commissioning and transfer verified digital assets. & KPI linkage to delivery outcome, handover maturity, continuity, and reuse. & Digital handover package including models, function blocks, and verification records stored in purchaser repository. \\ \hline
\end{tabular}
\end{table}

A proposed structure gives the purchaser a way to connect the intended verification with the work to be agreed and followed up during implementation. Its detail would need to be adapted to the project. For a transportation-system upgrade, this could mean a different virtual scope from that of a robot-station installation, while both still need an agreement on what verification records and models will be delivered. The requirements in Table~\ref{tab:req} should be examined in further projects before they are treated as an established baseline.

\subsection{Limitations}

One important consideration is that the two cases come from one purchaser organization and concern different technical tasks inherited by that organization. Furthermore, their installation-time comparisons also use different baselines, so the effect of VC cannot be isolated from the scope of the work, contractor practice or schedule pressure. Some quantitative measures were reconstructed from heterogeneous records, and the KPI scores are interpretive assessments whose anchors have not been tested across a wider sample. The study also did not measure realized reuse or scalability after these deliveries. These limitations are relevant when using the proposed requirements elsewhere: the cases provide grounds for further investigation, rather than an estimate of the outcome future projects should expect.

\section{Conclusion and Future Work}\label{sec:future}

The paper examined two implementation projects at Volvo Cars in which VC was introduced under different conditions. Both projects met their installation targets, but the completion of virtual verification and the delivery of digital assets differed. In Case~1, virtual work was included from prestudy and digital model transfer was specified before development. Case~2 introduced virtual support after the installation window was shortened, reached production startup on time, and continued debugging after restart. Its developed digital models remained with the contractor.

Following the projects from specification to handover brings the purchaser's continued access to the digital result into the assessment of VPC. The KPI profile describes this alongside delivery and readiness, while VC Framework Levels account for the different technical scopes. From the comparison, a provisional phase-specific requirement structure is proposed in Table~\ref{tab:req}. It connects the intended verification work with the arrangements needed to follow up and deliver its digital result.

The comparison does not establish how much of the schedule outcome can be attributed to VC, or how the transferred models were used in later projects. Further work should therefore follow additional implementations, refine the scoring anchors, and examine whether the proposed requirements help the purchaser obtain a useful result beyond production startup. The relation between model scope and verification purpose also needs to be examined across different types of production systems.




\bibliographystyle{./IEEEtran}
\bibliography{./IEEEabrv,./text/ref}

\end{document}